\documentclass[preprint2,tigten,letteredappendix,appendixfloats]{aastex7}

\usepackage{hyperref}
\usepackage{romannum}
\usepackage{amsmath}
\usepackage{amsmath}
\usepackage{float}

\begin{document}

\pagenumbering{arabic}

\title{Nancy Grace Roman Space Telescope: A First Look at the Number Density of Little Red Dots at $z\approx 2.2$ and 1.6
}

\author[0000-0001-7957-6202]{Bangzheng Sun} 
\affiliation{IPAC, California Institute of Technology, 1200 E California Blvd, Pasadena, CA 91125, USA}
\email{bzsun@ipac.caltech.edu}

\author[0000-0001-7592-7714]{Haojing Yan}
\affiliation{Department of Physics and Astronomy, University of Missouri-Columbia, 701 S College Ave, Columbia, MO 65201, USA}
\email{yanha@missouri.edu}

\author[0000-0002-4462-0709]{Kyle Finner} 
\affiliation{IPAC, California Institute of Technology, 1200 E California Blvd, Pasadena, CA 91125, USA}
\email{kfinner@ipac.caltech.edu}

\author[0009-0006-0299-0265]{Huimin Qu} 
\affiliation{IPAC, California Institute of Technology, 1200 E California Blvd, Pasadena, CA 91125, USA}
\email{huimin@ipac.caltech.edu}

\author[0000-0002-2885-8602]{Nikhil Padmanabhan} 
\affiliation{Depts of Physics and Astronomy, Yale University, New Haven, CT 06511, USA}
\email{nikhil.padmanabhan@yale.edu}

\author[0009-0004-6679-009X]{Keith Buckholz} 
\affiliation{Depts of Physics and Astronomy, Yale University, New Haven, CT 06511, USA}
\email{}

\author[0000-0001-7166-6035]{Vihang Mehta} 
\affiliation{IPAC, California Institute of Technology, 1200 E California Blvd, Pasadena, CA 91125, USA}
\email{vmehta@ipac.caltech.edu}

\author[0000-0002-6313-6808]{Gregory L. Walth} 
\affiliation{IPAC, California Institute of Technology, 1200 E California Blvd, Pasadena, CA 91125, USA}
\email{gwalth@ipac.caltech.edu}

\author[0000-0002-9382-9832]{Andreas Faisst} 
\affiliation{IPAC, California Institute of Technology, 1200 E California Blvd, Pasadena, CA 91125, USA}
\email{afaisst@ipac.caltech.edu}

\author[0000-0002-4749-2984]{Yun Wang} 
\affiliation{IPAC, California Institute of Technology, 1200 E California Blvd, Pasadena, CA 91125, USA}
\email{wang@ipac.caltech.edu}

\author[0000-0002-9136-8876]{Claudia Scarlata} 
\affiliation{School of Physics and Astronomy, University of Minnesota-Twin Cities, Minneapolis, MN 55455, USA}
\email{mscarlat@umn.edu}

\author[0000-0002-6313-6808]{Kalina V. Nedkova} 
\affiliation{IPAC, California Institute of Technology, 1200 E California Blvd, Pasadena, CA 91125, USA}
\email{knedkova@ipac.caltech.edu}

\author[0000-0002-1609-5687]{Lado Samushia}
\affiliation{Department of Physics, Kansas State University, 116 Cardwell Hall, Manhattan, KS 66506, USA}
\email{}

\author[0000-0002-6186-5476]{Shun Saito}
\affiliation{Department of Physics, Missouri University of Science and Technology, 1315 N. Pine St., Rolla MO 65409, USA} 
\email{}

\begin{abstract}

    Little Red Dots (LRDs) are one of the most surprising discoveries from the 
James Webb Space Telescope. They are abundant at $z\sim4$--8 but seem to 
decline in number density towards low redshifts. The decline, however, is not 
yet well quantified because their number density at lower redshifts remains 
poorly constrained due to the lack of wide-field optical-to-near-IR imaging and 
spectroscopy of sufficient spatial and spectral resolutions. The Nancy Grace 
Roman Space Telescope (Roman) offers an unprecedented opportunity to remedy this 
problem. Here, we present a first assessment of the LRD number density at 
$z\approx 2.2$ and 1.6 using the Roman commissioning data in the Abell~3128 
field (0.487~deg$^2$) and the Euclid Deep Field South (0.714~deg$^2$). We 
selected 72 and 367 compact sources at $m_{158}<24$~mag in the two fields, 
respectively, which have a V-shaped spectral energy distribution (SED) with the 
turnover point in either F106 or F087. The Roman prism and grism spectra afford 
us redshifts for 36 of these sources. Our final sample consists of 16 of
them (at $z=1.416$--2.537) that still maintain their V-shaped SEDs after 
subtracting the emission line contributions from their broad-band fluxes.
As the current data cannot 
assess the widths of their permitted lines, they remain as candidates. 
Assuming that they are indeed LRDs, they imply number density lower limits of 
$6.5\times10^{-7}$~Mpc$^{-3}$ and 
$2.2\times10^{-6}$~Mpc$^{-3}$ at $z\approx 2.2$ and 1.6, respectively. With its 
deep wide-field imaging and grism spectroscopic data soon be available, 
Roman will be able to make a self-contained measurement of the LRD number 
density down to $z\sim1$. 

\end{abstract}

\keywords{}

\section{Introduction} \label{sec:intro}

   One of the most profound discoveries from the James Webb Space Telescope 
(JWST) is an abundance population of compact and red sources at $z\gtrsim 4$ \citep[][]{Labbe2023,Furtak2023a,Kocevski2023,Harikane2023_lrd,Barro2024}, 
nowadays commonly referred to as ``Little Red Dots'' 
\citep[LRDs;][]{Matthee2024}. 
They are characterized by a ``V-shaped'' spectral energy distribution (SED), 
with a blue rest-frame ultraviolet continuum and a steep red rest-frame optical 
continuum that turn over near the Balmer limit 
\citep[][]{Labbe2025,Kocevski2025,Setton2025}. They have compact morphology that 
are (nearly) unresolved in JWST NIRCam images 
\citep[e.g.,][]{Kokorev2024,Akins2025}, and most of them have broad Balmer 
emission lines indicative of quasar-like accretion around super massive black
holes \citep[e.g.,][]{Kocevski2023,Harikane2023_lrd,Matthee2024,Greene2024}. 
At $4\lesssim z\lesssim 8$, they have number density of $10^{-5}$--$10^{-4}$~Mpc$^{-3}$ 
\citep[][]{Kokorev2024,Kocevski2025,Akins2025,Rinaldi2026,Zhuang2026}, 
which is significantly higher than the extrapolation of the UV-selected quasar 
luminosity function to low luminosity
\citep[][]{Harikane2023_lrd,Greene2024,Kokorev2024}.
All this makes them a significant, yet still poorly understood, component of the 
early black hole and galaxy census. 

   A possible evolutionary trend of LRDs has been shown, which suggests that
they appear to decline in abundance towards later cosmic times. Photometric 
selections over several square degrees find that LRDs with $M_{5500}<-20.5$~mag
are roughly an order of magnitude rarer at $z\sim2$--3 than at $z\sim5$
\citep[][]{Ma2026a}, and a spectroscopically calibrated follow-up over
$\sim20$~deg$^2$ shows that the number density of LRDs at $z\approx2.3$ is a 
factor of $\sim$35$\times$ lower than that at $z\sim6$ \citep[][]{Ma2026b}. 
At $z<1$, only a few tens of LRD analogs have been identified in ground-based 
surveys such as the Sloan Digital Sky Survey (SDSS) and the Dark Energy 
Spectroscopic Instrument survey (DESI), which lead to lower limits on the order
of $10^{-9}$~Mpc$^{-3}$ \citep[][]{Lin2026a,Lin2026b,Park2026}. 
Such a steep evolution provides important constraints to the LRD powering
mechanism, and a few models have been put forward to explain the trend. For
example, \citet[][]{Inayoshi2025} hypothesizes that the decline is naturally 
described by a log-normal profile in which the LRD phase is the first 
one or two accretion episodes of newly formed black holes. Alternative 
explanations include the evolution of their host halos and environments
\citep[][]{Zhang2026} or the growth of an extended stellar component that erases 
the compact, red appearance \citep[][]{Billand2026}. 

    The exact behavior of the decline, however, still remains poorly
quantified, and the disagreement between studies is very significant at 
$z\lesssim2$--3. For example, at $z\sim 2$, previously published number 
densities span almost two orders of magnitude, from 
$\sim7\times10^{-7}$~Mpc$^{-3}$ to $3\times 10^{-5}$~Mpc$^{-3}$ 
\citep[][]{Ma2026b,Weibel2026,Kapoor2026}. 
These discrepancies could be due to various reasons; to name just two:
(1) wide-area searches are based on photometry, and spectroscopic follow-up 
indicates that only about a quarter of such candidates are genuine LRDs; 
(2) spectroscopic samples from the JWST NIRCam wide-field slitless spectroscopy 
surveys could only secure redshifts for a few LRDs in fields of several tens of 
arcmin$^{2}$, so that the Poisson noise and cosmic variance could dominate. 
In addition, the luminosity limit and even the definition of LRDs also vary 
among different studies, which make a fair comparison of number densities
difficult. The situation is even less constrained at $z<2$: 
between a few measurements at $z\sim 2$ and the SDSS/DESI lower limits at $z<1$, 
there are only photometrically selected samples \citep[][]{Euclid2025} and no 
spectroscopically confirmed measurement of the LRD number density at all. 

   The Wide Field Instrument \citep[WFI;][]{Schlieder2024_wfi} onboard the Nancy 
Grace Roman Space Telescope (hereafter Roman) is the unique instrument to 
address this problem at $z\lesssim 2$. Both its imaging and grism share a field 
of view of 0.282~deg$^2$ per pointing, which is two orders of magnitude larger 
than that of JWST and HST, and therefore a sufficiently large area needed to 
find rare low-redshift LRDs can be obtained efficently with Roman WFI.
While Euclid surveys even larger areas, it has only the single broad 
VIS band at $\lambda_{\rm obs}\lesssim1\mu$m, which provides little basis for
selecting V-shaped SEDs at these low redshifts. 
Roman, in contrast, samples $0.5$--2.3~$\mu$m with more filters, 
which allows the V-shaped SED to be identified using Roman data alone at low redshifts. 
Moreover, its grism spectral range of $1.00$--1.93~$\mu$m covers H$\alpha$ at $0.52<z<1.94$ 
and [O~III] and H$\beta$ at $1.06<z<2.85$, which enables secure redshift
determination in the regime of interest. 

  Here, we present Roman's first assessment of the low-redshift LRD number 
density based on the data collected during its commissioning phase. The paper is 
structured as follows. We describe the observations and data in 
Section~\ref{sec:data} and present the sample selection in 
Section~\ref{sec:sample}. The derivation of number density lower limits is
given in Section~\ref{sec:density}. We discuss our results in
Section~\ref{sec:discussion}, which is followed by a summary in
Section~\ref{sec:summary}. 
Throughout this work, we adopt a flat $\Lambda$CDM cosmology with $H_0=70$~km~s$^{-1}$~Mpc$^{-1}$, $\Omega_m=0.30$, and $\Omega_\Lambda=0.70$, 
and all magnitudes are in the AB system.

\section{Data}\label{sec:data}

\subsection{Overview}\label{sec:dataoverview}

   Among the fields observed during the Roman commissioning phase up to 2026 
December 15, only two have data that allow this study: the Abell~3128 field
(hereafter ``A3128'') and the field within the Euclid Deep Field South
(hereafter ``EDFS''). Both have Roman imaging including at least an optical 
band for the SED-based selection and Roman grism or prism spectroscopy for
redshift identification on bright sources. 

    The galaxy cluster Abell~3128 is at $z=0.059$, and the A3128 field also 
contains a background galaxy cluster ACT-CL~J0330$-$5227 at $z=0.44$
\citep[][]{Werner2007,Hincks2010,Finner2026}. The WFI commissioning in this field (Roman 
PID~1061) took images in five bands (F062, F106, F146, F158, and F213) as well 
as grism spectroscopy, all in one pointing. These observations were done on 2026 
October 26--27 (both imaging and spectroscopy) and November 8 (spectroscopy at
the second position angle). The commissioning in the EDFS field (PID~1062) was
done on 2026 September 29 and October 11, which imaged two overlapping WFI 
pointings in six bands (F062, F087, F106, F129, F158, and F184) and took prism 
spectroscopy over approximately the same footprint.

\subsection{WFI Imaging Data}\label{sec:wfi-image} 

\begin{table*}
\centering
\caption{Median exposure times, $5\sigma$ depths, 
and the FWHM and half-light radius of the empirical PSFs, in the two fields used in this work. }
\label{tab:depth}
\begin{tabular}{l|cccc|cccc}
\hline\hline
 & \multicolumn{4}{c|}{A3128 (0.487\,deg$^2$)} & \multicolumn{4}{c}{EDFS (0.714\,deg$^2$)} \\
Filter & Exposure (s) & $5\sigma$ Depth (mag) & FWHM & $r_{50}$ & Exposure (s) & $5\sigma$ Depth (mag) & FWHM & $r_{50}$ \\
\hline
F062 & 4,491 & 28.28 & 0\farcs150 & 0\farcs108 & 1,841 & 27.90 & 0\farcs177 & 0\farcs124 \\
F087 & \nodata & \nodata & \nodata & \nodata & 1,841 & 27.64 & 0\farcs186 & 0\farcs130 \\
F106 & 1,929 & 27.43 & 0\farcs154 & 0\farcs125 & 1,841 & 27.54 & 0\farcs189 & 0\farcs141 \\
F129 & \nodata & \nodata & \nodata & \nodata & 1,841 & 27.50 & 0\farcs186 & 0\farcs152 \\
F146 & 1,518 & 27.85 & 0\farcs164 & 0\farcs142 & \nodata & \nodata & \nodata & \nodata \\
F158 & 1,929 & 27.29 & 0\farcs170 & 0\farcs149 & 1,841 & 27.41 & 0\farcs188 & 0\farcs163 \\
F184 & \nodata & \nodata & \nodata & \nodata & 2,448 & 27.09 & 0\farcs202 & 0\farcs198 \\
F213 & 1,929 & 25.85 & 0\farcs201 & 0\farcs205 & \nodata & \nodata & \nodata & \nodata \\
\hline
\end{tabular}
\raggedright
\tablecomments{Exposure times and depths are medians over the footprint of each field.
Depths are for point sources, estimated from the dispersion of the fluxes in empty apertures of $r=0\farcs2$. 
Empirical PSFs were constructed for each field following the same method as in \citet[][]{LY2022} 
to measure their full-width at half maximum (FWHM) and half-light radius ($r_{50}$). 
} 
\end{table*}

    We started our own reduction from the Roman Level 2 products retrieved from 
the Mikulski Archive for Space Telescopes (MAST), which are the count-rate 
images of each detector in every exposure. They were generated by the Roman 
Science Operations Center with {\tt romancal 1.2.0}\footnote{\href{https://github.com/spacetelescope/romancal}{https://github.com/spacetelescope/romancal}} under the CRDS context 
{\tt roman\_0104.pmap}. The exposure-level processing that produced them 
includes ramp fitting, assignment of the distortion-corrected WCS, flat 
fielding, flux calibration, and astrometric alignment.

   Before coadding, each exposure was corrected for a repeatable large-scale 
background pattern, which is largely a sensitivity variation. The correction 
flattens the background to 0.2--1.2\% of the sky and changes source fluxes by up 
to $\sim$1\%, depending on where sources fall on the detectors.

    All individual exposures were registered to the astrometry of Gaia DR3. 
The processed exposures were then stacked with the mosaic pipeline in
{\tt romancal 1.2.0} (sky matching, outlier rejection, and drizzling with
pixfrac = 1) onto a 0\farcs055 grid for A3128 and 0\farcs10 for EDFS. The 
mosaics are in units of MJy~sr$^{-1}$, and the AB magnitude zero points are
26.770 mag for A3128 and 25.472 mag for EDFS, respectively. 

    The median exposure times and the 5~$\sigma$ point-source depths measured 
with $r=0\farcs2$ are listed in Table~\ref{tab:depth}. The mosaics cover 
0.487~deg$^2$ in A3128 and 0.714~deg$^2$ in EDFS, respectively. As mentioned 
below, we do not use F146 in A3128 because the photometric information contained 
in this very wide band (0.93--2.00~$\mu$m) is redundant given that both F106 and 
F158 are available.

\subsection{Photometry}\label{sec:photometry}

   We used {\sc SExtractor} \citep[][]{Bertin1996} in the dual-image mode for 
source extraction and photometry. The F158 image was set as the detection image
in both fields, and we adopted {\tt MAG\_ISO} magnitudes to minimize the 
background noise.
As F158 is the reddest band among those used in our sample selection (see 
Section~\ref{sec:v-sed}) and has the largest point spread function (PSF) among 
them, the {\tt MAG\_ISO} aperture defined in the F158 image would not introduce
an artificial suppression of the fluxes in the bluer bands. 

    We applied a $5\times5$ Gaussian convolution filter with a full width at 
half maximum (FWHM) of 2 pixels. The detection and analysis thresholds were set 
to 1.0. The photometric errors were estimated using the ``root mean square'' 
(rms) maps that we derived using the 
{\sc astroRMS} tool\footnote{Courtesy of M. Mechtley; see \href{https://github.com/mmechtley/astroRMS}{https://github.com/mmechtley/astroRMS}}.
Hereafter, we denote $m_{062}$, $m_{087}$, $m_{106}$, $m_{129}$, $m_{146}$, 
$m_{158}$, $m_{184}$, and $m_{213}$ as the magnitudes in the WFI F062, F087, 
F106, F129, F146, F158, F184, and F213 bands, respectively.

\begin{figure*}
    \centering
    \includegraphics[width=0.99\linewidth]{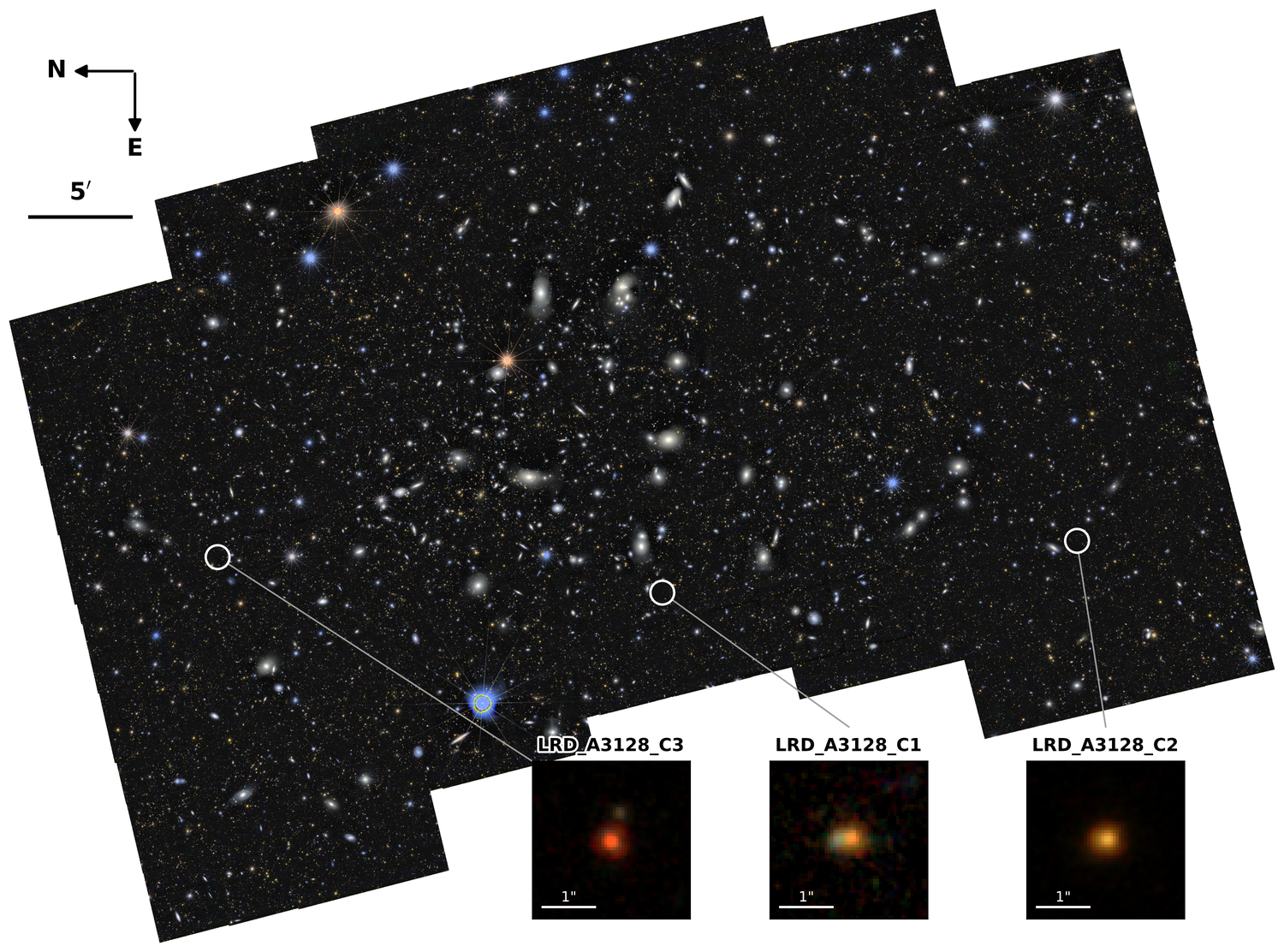}
    \caption{Color image of the Abell~3128 field (A3128) constructed from
    the Roman commissioning data, using F158, F106 and F062 for red, green
    and blue, respectively. The field orientation and scale are as marked.
    The white circles indicate the positions of the three candidate LRDs in the 
    final sample, whose zoomed-in images are shown in the cutouts. Note that
    {\tt LRD\_A3128\_C1} has a blue companion (by projection); the LRD is the
    one to right in the zoom-in image.
    }
    \label{fig:a3128-field-rgb}
\end{figure*}

\begin{figure*}
    \centering
    \includegraphics[width=0.99\linewidth]{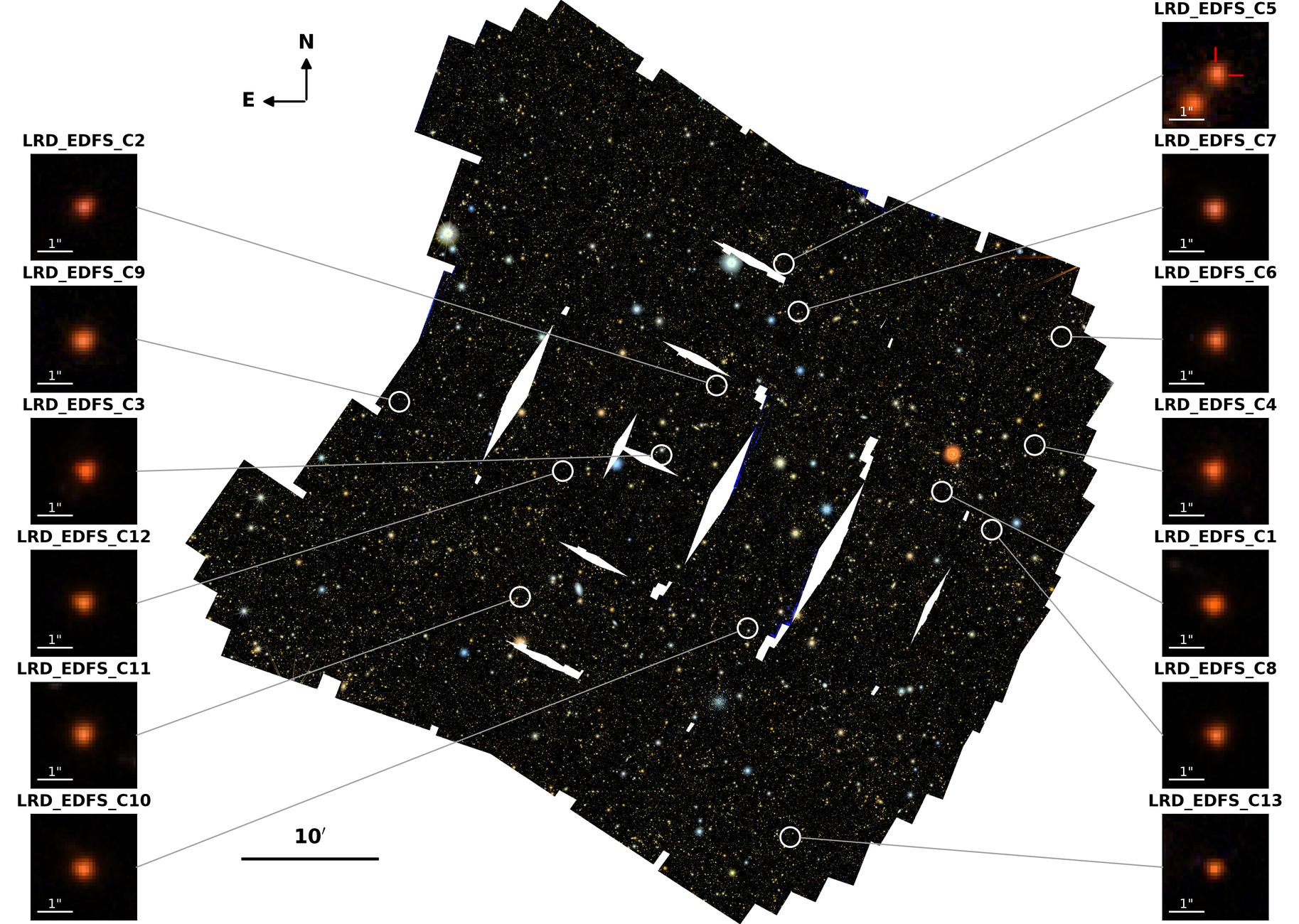}
    \caption{Similar to Figure~\ref{fig:a3128-field-rgb} but for the Euclid
    Deep Field South (EDFS).
    }
    \label{fig:edfs-field-rgb}
\end{figure*}

\subsection{WFI Grism and Prism Data}\label{sec:spec-data}

   The WFI grism covers 1.00--1.93~$\mu$m with a resolving power of 
$\sim$475--900. The grism commissioning observations in A3128 consist of 18
exposures of 190 seconds each, obtained in two passes (each with 9 exposures) 
whose position angles (PA) differ by $10^\circ$. The WFI prism covers 
0.75--1.80~$\mu$m with a resolving power of $\sim$100.
The prism commissioning observations in EDFS were done in two WFI pointings, 
and each pointing was observed in two passes with the PA differing by $5^\circ$. 
In each pass, three exposures of 303 seconds each were taken. 
These observations covered a total of 0.64~deg$^2$, among which 0.43~deg$^2$ was observed in both passes with a total exposure time of 1,820~seconds; 
the other 0.21~deg$^2$ was observed in only one pass for 910~seconds. 

   These spectroscopic data were reduced using 
   {\sc Roman Disperser On Sky} ({\sc RDOS})\footnote{Based on {\sc Roman Disperser} (N. Padmanabhan et al., in preparation); see \url{https://github.com/roman-grs-pit/roman_disperser}}
and we refer to B.~Sun et al. (in preparation) for details. 
The 1D spectra were extracted within an aperture of $0\farcs55$ in width 
centered on the trace for the sources of interest. The 5~$\sigma$ line flux 
limit of the grism data ranges from 
7 to 13$\times10^{-17}$~erg~s$^{-1}$~cm$^{-2}$, 
with the median of $\sim9\times10^{-17}$~erg~s$^{-1}$~cm$^{-2}$, and that of the
prism data ranges from 6 to 11$\times10^{-17}$~erg~s$^{-1}$~cm$^{-2}$ with the 
median of $\sim8\times10^{-17}$~erg~s$^{-1}$~cm$^{-2}$.

\section{Sample Selection}\label{sec:sample}

\subsection{Candidates with a V-shaped SED} \label{sec:v-sed}

    We first selected the LRD candidates by searching for objects with a
V-shaped SED based on photometry. The turnover point of the V shape is at the 
Balmer limit \citep[rest-frame 3645~\AA;][]{Setton2025}, and therefore the 
band that samples the turnover determines the redshift range of the LRD 
selection. We used two sets of bands that target two broad redshift ranges. 

    The first set consists of F062, F087 and F129, of which F087 is to locate 
the turnover point. We will refer to it as the ``z1p4'' selection for 
simplicity, as the central wavelength of F087 roughly corresponds to that of
Balmer limit at $z\approx 1.4$. This selection was only applied to the EDFS 
field because neither F087 nor F129 is available in A3128. We used a loose 
requirement that the flux density in $f_{\lambda}$ is smallest in F087 among the
three bands. In AB magnitudes, these correspond to $m_{062}-m_{087}<0.703$ and
$m_{087}-m_{129}>0.857$~mag. The second set consists of F062, F106 and F158, of 
which F106 is to locate the turnover point. Similarly, we will refer to it as 
the ``z2'' selection, as the central wavelength of F106 roughly corresponds to 
that of Balmer limit at $z\approx 2$. This selection was applied to both fields. 
Following the same methodology, we required that the flux density in 
$f_{\lambda}$ is smallest in F106 among the three bands, which corresponds to 
$m_{062}-m_{106}<1.133$ and $m_{106}-m_{158}>0.863$~mag.

   In both cases, we required S/N~$\geq5$ in the two redder bands (among the 
three selection bands) and S/N~$\geq2$ in F062. This was to avoid large number of
contaminators due to highly inaccurate colors that would otherwise happen.
In EDFS, 30,289 and 16,266 sources satisfy the criteria of the z1p4 selection
and the z2 selection, respectively. 
In A3128, 8,493 sources satisfy the criteria of the z2 selection.

\subsection{Filtering by Compactness}\label{sec:compactness}

    LRDs are spatially unresolved or only marginally resolved even by JWST/
NIRCam, with typical effective radii of $\lesssim100$--300~pc 
\citep[][]{Akins2025,Guia2024,Kokorev2024} and as small as $\lesssim35$~pc in a
strongly lensed case \citep[][]{Furtak2023a}. 
Therefore, an LRD is expected to be close to point-like in Roman WFI images
as well. We required the candidates to be very compact in F158, 
which is the detection band and is on the redder side of the turnover. 
We used the half-light radius $r_{50}$ measured by {\sc SExtractor}
({\tt FLUX\_RADIUS} when {\tt PHOT\_FLUXFRAC} is set to 0.5) and retained only
the sources with $r_{50}<1.5$ times that of the measured $r_{50}$ of the PSF (see
Table~\ref{tab:depth}). The PSF sizes across the WFI FoV are not yet fully
characterized, and the factor 1.5 is to account for the variation across such a 
large field. After this step, 3,044 sources were left in A3128. 
In EDFS, 9,522 and 5,653 sources were left in the z1p4 selection and the z2
selection, respectively.

    Most of these sources are faint: 96\% of them in A3128 and $\sim94\%$--97\% 
of those in EDFS have $m_{158}\geq24$~mag, where the compactness assessment
using the current data could be unreliable because $r_{50}$ of the galaxies 
becomes comparable to the PSF.
We therefore limited our sample to $m_{158}<24$~mag, 
which resulted in 115 sources in A3128, and 563 and 197 sources in EDFS for the 
z1p4 and the z2 selection, respectively.
The z1p4 and z2 selections overlap significantly,
and 126 objects in EDFS were selected by both. Counting only the unique sources,
this step left 634 unique candidates in EDFS. 
We then visually inspected the images and SEDs of these 749 sources (from both
fields) in all passbands 
and rejected 43 objects in A3128 and 267 in EDFS, all of which are extended sources with a compact core. 
After this step, we are left with 72 and 367 candidates in A3128 and EDFS, 
respectively.

\subsection{Spectroscopic Identifications}\label{sec:spec}

   Most sources whose redshifts can be identified by Roman spectroscopy are 
strong emitters of [O~III] and/or H$\alpha$. The grism covers [O~III] from 
$z\approx 1.00$ to 2.85 and H$\alpha$ from $z\approx 0.52$ to 1.94, while the 
prism covers [O~III] from $z\approx 0.50$ to 2.59 and H$\alpha$ from 
$z\approx 0.14$ to 1.74. 

   As mentioned above, the A3128 grism data were taken at two position 
angles separated by $\sim10^\circ$. Of the 72 candidates in this field, 57 are 
covered by at least one exposure at each position angle. Among them, five have 
emission lines, which are detected at both position angles and at the same 
wavelengths and therefore cannot be contamination from other objects (i.e., 
either a zeroth-order image or an overlapping first-order spectrum). 
Table~\ref{tab:zspec} in Appendix~\ref{app:zspec} lists all of these redshift 
measurements. They are identified at $z=2.249$ to 2.537 based on the 
[O~III]$\lambda$$\lambda$4959,5007 doublet.

   In EDFS, 167 of the candidates have at least one emission line detected.  
Due to the difficulty in discerning lines in the low-resolution prism data,
only the objects that have detections of two widely separated lines can be 
securely identified. Here we only retained the ones that have two lines detected
at $\geq4\sigma$. In total, 31 objects in EDFS satisfy this requirement. These
objects are also reported in Table~\ref{tab:zspec}.

    Among the candidates in the z1p4 selection, 26 have secure redshifts thus
identified: 16 of them are at $z=1.416$--1.715 identified by both [O~{\sc iii}] 
and H$\alpha$, one has H$\alpha$ and [O~{\sc ii}] at $z=1.685$, and nine are
at $z=1.723$--2.194 identified by [O~{\sc iii}] and [O~{\sc ii}] or H$\beta$.
For the candidates in the z2 selection, eight have secure redshifts: seven 
are at $z=1.977$--2.500 identified by [O~{\sc iii}] and [O~{\sc ii}] or 
H$\beta$, and one is identified at $z=1.416$ by [O~{\sc iii}] and H$\alpha$. 
Three of these eight z2-selected sources are also in the z1p4 selection, which
again reflect the fact that the selection windows of z1p4 and z2 overlap 
significantly.

\subsection{Final Sample}\label{sec:final_sample}

   Our final sample was derived from the ones that have secure redshifts 
determined in the above. With the redshifts known, we re-examined their fluxes 
in the selection bands to further confirm that their V-shaped SEDs 
pertain to the continuum behavior of LRDs but not due to strong emission lines 
boosting the flux. 

   In the EDFS z1p4 selection, the [O~III] doublet shifts into the F129 band. 
Based on the line fluxes measured from the spectrum, we subtracted the 
contribution of the [O~III] doublet from the F129 flux of each of the 26 
identified z1p4 sources in this field. Thirteen of them still have a V-shaped 
continuum after the subtraction. 

   In the z2 selection, the [O~III] doublet (or the H$\alpha$ line for the one 
at $z=1.416$) shifts into the F158 band, and the F158 flux was subtracted of its 
contribution for each source in the same way as above. Of the five in the A3128 
field, three survive after this step, at $z=2.537$, 2.307, and 2.255, 
respectively. Of the eight identified EDFS z2 sources, three survived, and are
at $z=1.416$, 1.981, and 2.030, respectively.
 
\begin{figure*}
    \centering
    \includegraphics[width=0.99\linewidth]{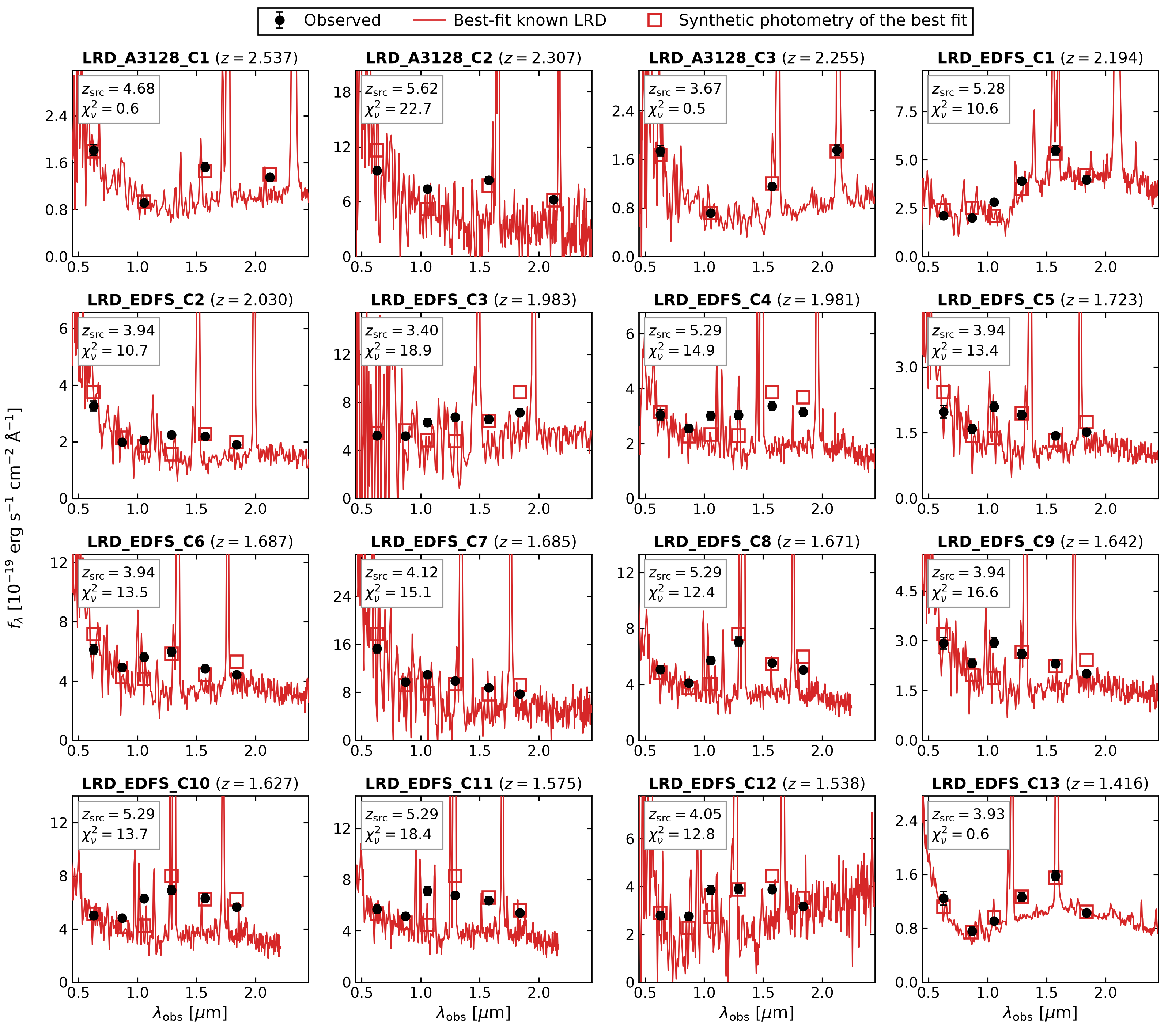}
    \caption{ 
    Fitting of the SEDs of the 16 candidate LRDs in our final sample to the
    158 known LRDs that have JWST/NIRSpec confirmation. Black filled circles show 
    the observed Roman WFI photometry of our object. The spectrum in red is not 
    the spectrum of our object but is the NIRSpec spectrum of the best-fit, known 
    LRD shifted to the redshift of our object; the original redshift of the best-
    fit LRD is indicated as $z_{\rm src}$, and the red open squares show its 
    synthetic WFI photometry. 
    }
    \label{fig:spec_comparison}
\end{figure*}

   An important characteristics of LRDs is that their Balmer lines have a broad
component indicative of AGN-like accretion, however, we cannot perform this
check for our objects because H$\beta$ is too weak to measure the line width
reliably and H$\alpha$ either is out of the grism spectral range or is in the 
prism data that do not have a sufficient spectral resolution. Therefore, we 
took a different approach for assessment: we examined whether their SEDs are 
consistent with those of known LRDs. We compiled 158 LRDs at $z\approx 2$--9.3
that have JWST/NIRSpec PRISM spectra, which are from 
\citet[][]{degraaff2026}, \citet[][]{Hviding2025}, and \citet[][]{Barro2025}.
These NIRSpec spectra were obtained from the DAWN JWST Archive\footnote{\href{https://dawn-cph.github.io/dja/spectroscopy/nirspec/}{https://dawn-cph.github.io/dja/spectroscopy/nirspec/}} (DJA). 
While it is certain that these spectra are not exhaustive of the LRD family,
they are the best that are available to date.
The spectra were shifted to the redshift of the candidate and integrated 
over the WFI passband throughput curves to obtain the synthetic fluxes, and an
observed SED was fitted to each of them by using the standard least-$\chi^2$
method to find the best fit. 
Spectra that do not fully cover any of the WFI bands or whose synthetic fluxes 
have ${\rm S/N}<3$ in any band were discarded. 
The only free parameter for the fitting was the normalization, 
and an error of 0.05~mag was added in quadrature to the photometry to account 
for possible systematics. As Figure~\ref{fig:spec_comparison} shows, 
all the 16 unique objects survived the V-shape continuum scrutiny above can be
reasonably fitted.

    To summarize, our final sample thus consists of 16 highly promising 
candidate LRDs: 13 in EDFS (all in the z1p4 selection, with three of them also 
in the z2 selection) and three in A3128 (all from the z2 selection).

\begin{figure*}[hbt!]
    \centering
    \includegraphics[width=0.99\linewidth]{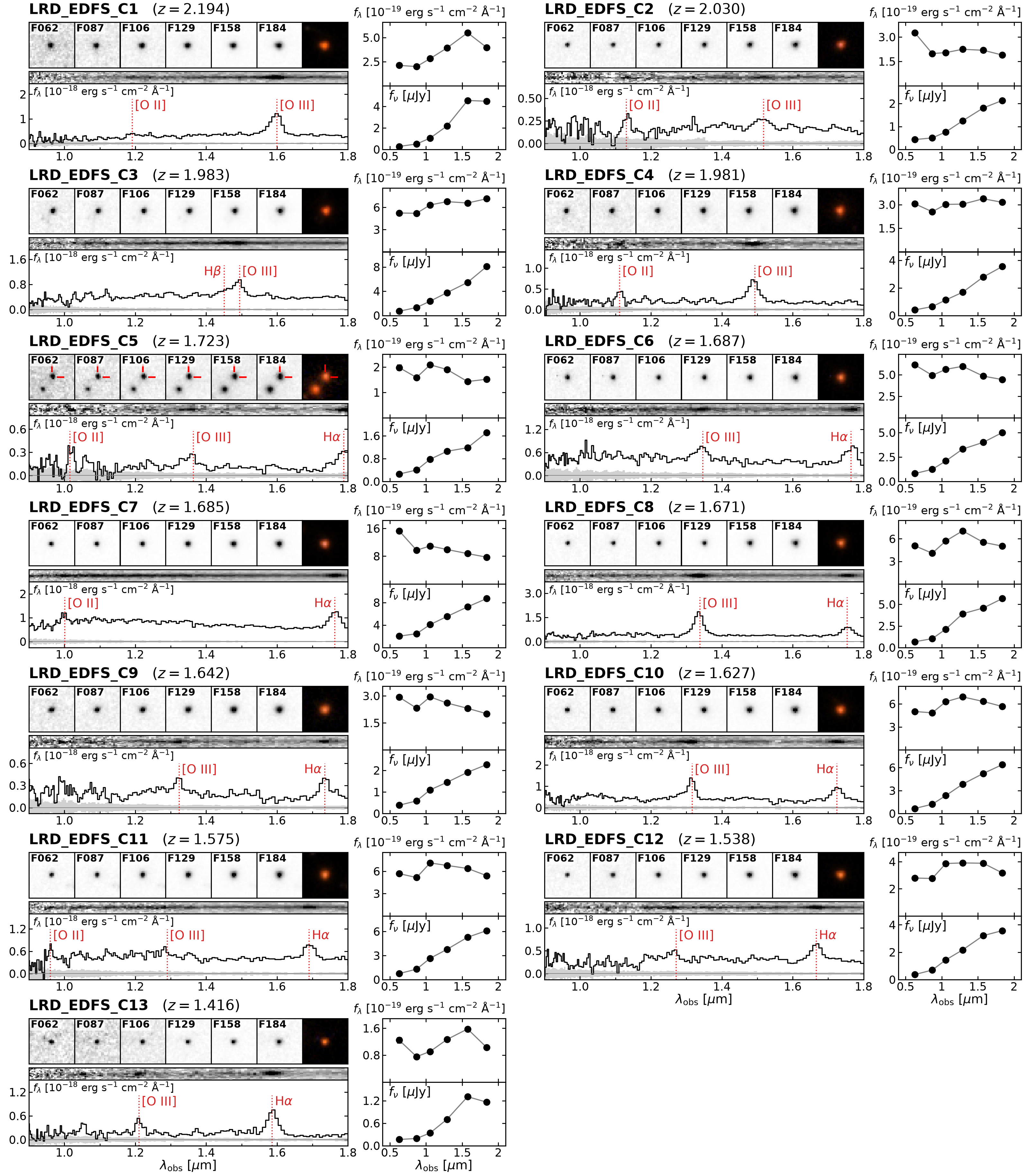}
    \caption{LRD candidates in the EDFS field. The object IDs and redshifts are
    as labeled. For each source, the top row shows the image cutouts
    ($3^{\prime\prime}\times3{\prime\prime}$ in size) in the WFI bands and 
    a color composite (blue: F062; green: F106+F158; red: F158+F184), 
    and its SED in $f_\lambda$ and $f_\nu$. The bottom row shows the stacked 2D 
    prism spectrum and the extracted 1D spectrum, with the gray band indicating
    the $\pm1\sigma$ uncertainty. The red dotted lines mark the positions of the 
    identified emission lines. 
    }
    \label{fig:edfs-sample}
\end{figure*}

\begin{figure*}[hbt!]
    \centering
    \includegraphics[width=0.99\linewidth]{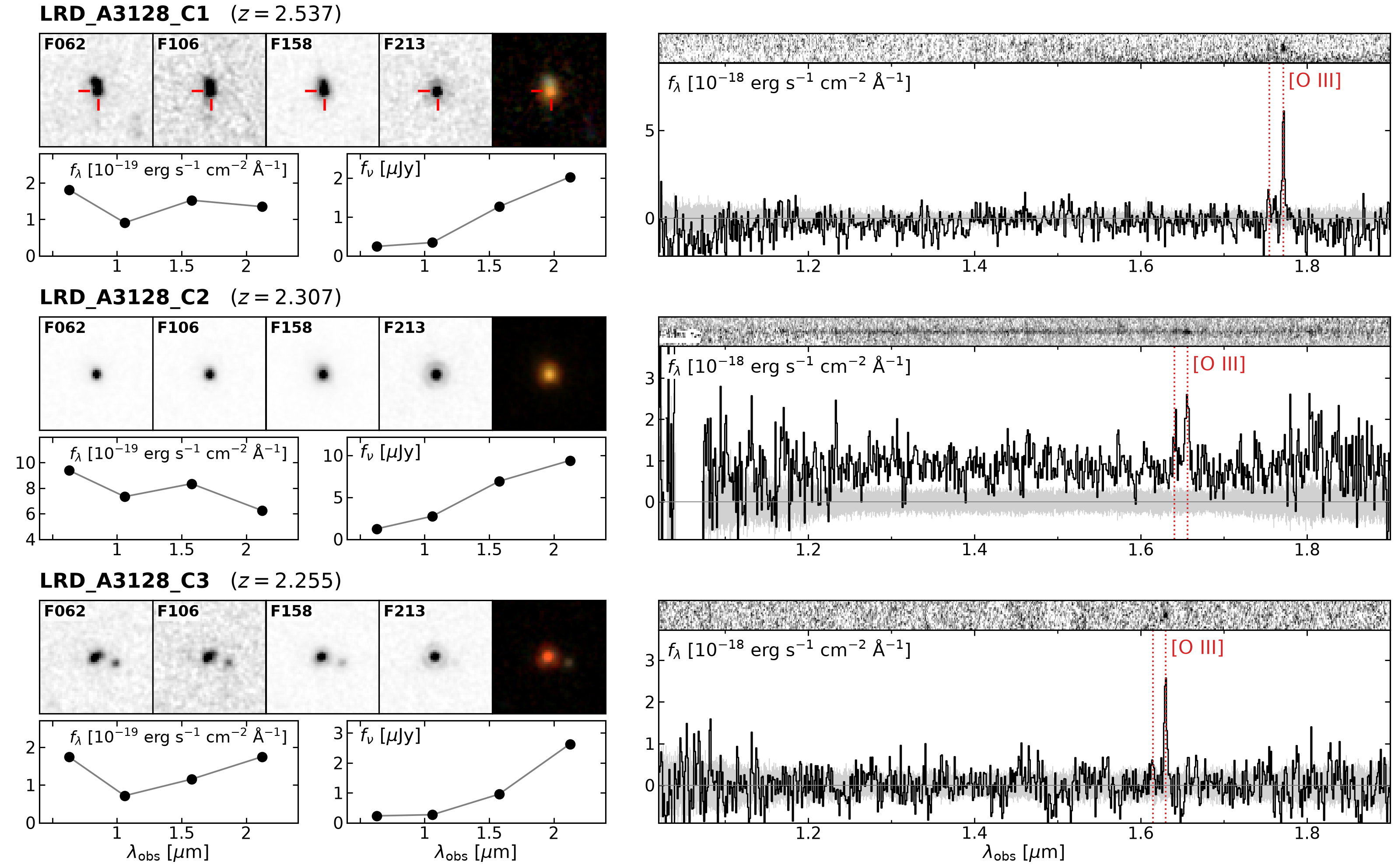}
    \caption{Similar to Figure~\ref{fig:edfs-sample} but for the LRD candidates in
    the A3128 field. The red channel in the color composite is made from 
    F158+F213 instead. The 2D and 1D grism spectra are shown in the right panel, 
    where the red dotted lines mark the positions of the
    [O~{\sc iii}]$\lambda$$\lambda$4959,5007 lines used in the redshift 
    identification. Note that LRD\_A3128\_C1 is the southern object of a close 
    pair (by projection), which is highlighted by the red ticks. 
    }
    \label{fig:a3128-sample}
\end{figure*}

Figure~\ref{fig:a3128-field-rgb} and~\ref{fig:edfs-field-rgb} shows the A3128 and 
EDFS fields and the positions of the retained LRDs in the final sample. 
The image stamps, SEDs, and spectra of the objects in the final sample 
are presented in Figure~\ref{fig:edfs-sample} and Figure~\ref{fig:a3128-sample},
respectively, and their positions and photometry in the WFI passbands are 
summarized in Table~\ref{tab:sample}. 
Their redshifts and fluxes of critical emission lines are presented in 
Table~\ref{tab:lines}.

\begin{table*}
\centering
\tiny
\caption{Coordinates and photometry of all LRD candidates. \label{tab:sample}}
\begin{tabular}{lccccccccc}
\hline\hline
ID & R.A. (deg) & Decl. (deg) & F062 & F087 & F106 & F129 & F158 & F184 & F213 \\
\hline
LRD\_A3128\_C1 & 52.861016 & $-52.616196$ & $25.45\pm0.02$ & \nodata & $25.07\pm0.03$ & \nodata & $23.65\pm0.01$ & \nodata & $23.13\pm0.02$ \\ 
LRD\_A3128\_C2 & 52.783560 & $-52.946397$ & $23.67\pm0.01$ & \nodata & $22.80\pm0.01$ & \nodata & $21.80\pm0.01$ & \nodata & $21.47\pm0.01$ \\ 
LRD\_A3128\_C3 & 52.824138 & $-52.261268$ & $25.50\pm0.02$ & \nodata & $25.33\pm0.04$ & \nodata & $23.95\pm0.01$ & \nodata & $22.85\pm0.01$ \\ 
LRD\_EDFS\_C1 & 58.346471 & $-49.358366$ & $25.29\pm0.07$ & $24.65\pm0.05$ & $23.85\pm0.02$ & $23.06\pm0.01$ & $22.26\pm0.01$ & $22.27\pm0.01$ & \nodata \\ 
LRD\_EDFS\_C2 & 58.766927 & $-49.230811$ & $24.82\pm0.04$ & $24.65\pm0.04$ & $24.20\pm0.03$ & $23.66\pm0.02$ & $23.26\pm0.01$ & $23.08\pm0.01$ & \nodata \\ 
LRD\_EDFS\_C3 & 58.869056 & $-49.315403$ & $24.30\pm0.04$ & $23.60\pm0.02$ & $22.97\pm0.01$ & $22.46\pm0.01$ & $22.06\pm0.01$ & $21.63\pm0.01$ & \nodata \\ 
LRD\_EDFS\_C4 & 58.174667 & $-49.300971$ & $24.89\pm0.05$ & $24.38\pm0.04$ & $23.77\pm0.02$ & $23.34\pm0.02$ & $22.79\pm0.01$ & $22.53\pm0.01$ & \nodata \\ 
LRD\_EDFS\_C5 & 58.642467 & $-49.083025$ & $25.36\pm0.06$ & $24.89\pm0.05$ & $24.17\pm0.03$ & $23.84\pm0.02$ & $23.72\pm0.02$ & $23.32\pm0.01$ & \nodata \\ 
LRD\_EDFS\_C6 & 58.127057 & $-49.168876$ & $24.13\pm0.03$ & $23.66\pm0.03$ & $23.10\pm0.02$ & $22.60\pm0.01$ & $22.39\pm0.01$ & $22.15\pm0.01$ & \nodata \\ 
LRD\_EDFS\_C7 & 58.615289 & $-49.140648$ & $23.14\pm0.01$ & $22.93\pm0.01$ & $22.37\pm0.01$ & $22.05\pm0.01$ & $21.75\pm0.01$ & $21.55\pm0.01$ & \nodata \\ 
LRD\_EDFS\_C8 & 58.253043 & $-49.404125$ & $24.34\pm0.03$ & $23.87\pm0.02$ & $23.08\pm0.01$ & $22.42\pm0.01$ & $22.25\pm0.01$ & $22.02\pm0.01$ & \nodata \\ 
LRD\_EDFS\_C9 & 59.357289 & $-49.249497$ & $24.93\pm0.04$ & $24.48\pm0.03$ & $23.80\pm0.02$ & $23.50\pm0.01$ & $23.20\pm0.01$ & $23.01\pm0.01$ & \nodata \\ 
LRD\_EDFS\_C10 & 58.708646 & $-49.525213$ & $24.35\pm0.04$ & $23.68\pm0.03$ & $22.98\pm0.02$ & $22.44\pm0.01$ & $22.10\pm0.01$ & $21.89\pm0.01$ & \nodata \\ 
LRD\_EDFS\_C11 & 59.133775 & $-49.487115$ & $24.21\pm0.03$ & $23.61\pm0.02$ & $22.84\pm0.01$ & $22.46\pm0.01$ & $22.09\pm0.01$ & $21.94\pm0.01$ & \nodata \\ 
LRD\_EDFS\_C12 & 59.053690 & $-49.334702$ & $24.98\pm0.05$ & $24.29\pm0.03$ & $23.51\pm0.02$ & $23.06\pm0.01$ & $22.63\pm0.01$ & $22.52\pm0.01$ & \nodata \\ 
LRD\_EDFS\_C13 & 58.627409 & $-49.778610$ & $25.86\pm0.07$ & $25.70\pm0.08$ & $25.08\pm0.05$ & $24.28\pm0.02$ & $23.61\pm0.01$ & $23.74\pm0.02$ & \nodata \\ 
\hline
\end{tabular}
\end{table*}

\begin{table*}
\caption{Spectroscopic redshifts and emission-line measurements of the LRD candidates. 
}
\label{tab:lines}
\centering
\begin{tabular}{lcccccc}
\hline\hline
ID & $z_{\rm spec}$ & $f_{\rm H\alpha}$ & $f_{\rm [O\,III]\,5007}$ & $f_{\rm [O\,III]\,4959}$ & $f_{\rm H\beta}$ & $f_{\rm [O\,II]}$ \\
\hline
LRD\_A3128\_C1 & $2.537\pm0.001$ & \nodata & $24.0\pm2.3$ & $6.8\pm1.5$ & $<3.4$ & \nodata \\ 
LRD\_A3128\_C2 & $2.307\pm0.001$ & \nodata & $10.5\pm1.4$ & $3.0\pm1.1$ & $<2.3$ & \nodata \\ 
LRD\_A3128\_C3 & $2.255\pm0.001$ & \nodata & $12.8\pm1.9$ & $<2.8$ & $<3.0$ & \nodata \\ 
LRD\_EDFS\_C1 & $2.194\pm0.003$ & \nodata & $30.7\pm0.8$ & \nodata & $3.3\pm1.0$ & $5.1\pm1.1$ \\ 
LRD\_EDFS\_C2 & $2.030\pm0.006$ & \nodata & $3.1\pm0.6$ & \nodata & $<1.6$ & $6.0\pm1.2$ \\ 
LRD\_EDFS\_C3 & $1.983\pm0.004$ & \nodata & $18.4\pm1.1$ & \nodata & $8.1\pm1.6$ & $<3.7$ \\ 
LRD\_EDFS\_C4 & $1.981\pm0.003$ & \nodata & $21.6\pm1.0$ & \nodata & $3.1\pm1.2$ & $8.0\pm1.7$ \\ 
\hline
LRD\_EDFS\_C5 & $1.723\pm0.005$ & $8.9\pm2.0$ & $5.0\pm0.8$ & \nodata & $<2.0$ & $7.1\pm1.4$ \\ 
LRD\_EDFS\_C6 & $1.687\pm0.004$ & $19.9\pm2.4$ & $11.6\pm1.3$ & \nodata & $<3.6$ & $<4.1$ \\ 
LRD\_EDFS\_C7 & $1.685\pm0.003$ & $31.2\pm1.6$ & $2.8\pm1.0$ & \nodata & $<2.3$ & $8.3\pm1.5$ \\ 
LRD\_EDFS\_C8 & $1.671\pm0.003$ & $24.9\pm1.7$ & $44.3\pm1.1$ & \nodata & $<2.7$ & $<3.7$ \\ 
LRD\_EDFS\_C9 & $1.642\pm0.004$ & $11.9\pm1.1$ & $5.6\pm0.8$ & \nodata & $<2.0$ & $<3.1$ \\ 
LRD\_EDFS\_C10 & $1.627\pm0.003$ & $34.1\pm2.5$ & $29.4\pm1.9$ & \nodata & $7.5\pm2.0$ & $<5.6$ \\ 
LRD\_EDFS\_C11 & $1.575\pm0.003$ & $20.4\pm1.3$ & $6.9\pm1.4$ & \nodata & $<4.0$ & $8.2\pm1.7$ \\ 
LRD\_EDFS\_C12 & $1.538\pm0.003$ & $15.8\pm1.0$ & $5.0\pm1.1$ & \nodata & $<3.0$ & $4.6\pm1.7$ \\ 
LRD\_EDFS\_C13 & $1.416\pm0.003$ & $20.8\pm1.1$ & $6.9\pm1.0$ & \nodata & $<2.8$ & $<3.2$ \\ 
\hline
\end{tabular}
\raggedright
\tablecomments{Fluxes are in units of $10^{-17}$\,erg\,s$^{-1}$\,cm$^{-2}$, and upper limits are $2\sigma$ estimated from the fluctuation of the local continuum level. 
For the EDFS sources, the [O~III] doublet is unresolved in the prism spectra; 
we fit it with the $\lambda4959/\lambda5007$ ratio fixed to 1/2.98 and list the flux of $\lambda5007$ only. 
}
\end{table*}

\section{Number Density Lower Limits}\label{sec:density}

   We use the classic $1/{\rm V_{max}}$ method to calculate the number density,
where ${\rm V_{max}}$ is the maximum volume within which the target in question 
can still be detected and selected. For each object $i$ within a group of total 
number of $N$, its ${\rm V_{max}}^i$ is calculated, and the number density of 
this group is $\displaystyle\sum_{i=1} ^{N} 1/{\rm V_{max}}^i$. 
As our spectroscopic confirmation of the candidates are highly incomplete,
our final sample can only be used to derive lower limits to the number density. 

   The major factor determines ${\rm V_{max}}$ for our objects is the 
photometric selection of V-shaped SED, and the question is over what redshift 
range the sources in our final sample could still be selected by the color
criteria in Section~\ref{sec:v-sed}. Although the turnover point is known to be 
at the Balmer limit, the ``V'' shape is not a sharp feature and varies greatly 
among the known LRDs at the same redshift. Therefore, there is no single 
redshift selection window applicable to all, and it has to be derived on a 
source-by-source basis.

   For each object in our final sample, we use its best-fit LRD spectrum 
(see Figure~\ref{fig:spec_comparison}) to synthesize the magnitudes in its
selection bands over a wide range of redshifts at a step size of 
$\Delta z=0.01$. 
The redshift selection window for this object is then set by the redshift lower 
and upper bounds where its synthesized colors would no longer meet the selection 
criteria. The grism/prism spectral coverages are wide
enough that they would not reduce these ranges. The objects in our final sample 
are all bright and are strong line emitters, and none of them would be missed
due to cosmological dimming within their redshift selection window. In the end,
${\rm V_{max}}^i$ for a given object $i$ is the co-moving volume that the survey
area (0.36~deg$^2$ for Abell~3128 and 0.64~deg$^2$ for EDFS) corresponds to within its redshift selection window. 

    Based on the redshift distribution of our sources in the final sample, we 
separate them into two groups (as indicated by the horizontal bar in 
Table~\ref{tab:lines}), which have averaged redshift of 2.18 (hereafter 
``$z\approx 2.2$'') and 1.62 (hereafter ``$z\approx 1.6$''), respectively. For 
each group, we sum the $1/{\rm V_{max}}$ values of the objects in the group to 
obtain the combined limit. These are $6.5\times10^{-7}$~Mpc$^{-3}$ at 
$z\approx 2.2$ and $2.2\times10^{-6}$~Mpc$^{-3}$ at $z\approx 1.6$, respectively.

    These lower limits are shown in Figure~\ref{fig:lrd_nd} and compared to the 
results from the literature. The blue and pink bars of varying grayscale 
indicate the redshift ranges where the lower limits are applicable. A bar in
blue is assigned to each object in the $z\approx 2.2$ group, and its width is
the redshift range that determines its ${\rm V_{max}}$; the blue bar in the
plot is the stack of the seven individual blue bars of the objects in this group.
The pink bar in the plot is made in the same way for the $z\approx 1.6$
group.

\section{Discussion}
\label{sec:discussion}

\subsection{Implication of the results} 

\begin{figure*}
    \centering
    \includegraphics[width=0.99\linewidth]{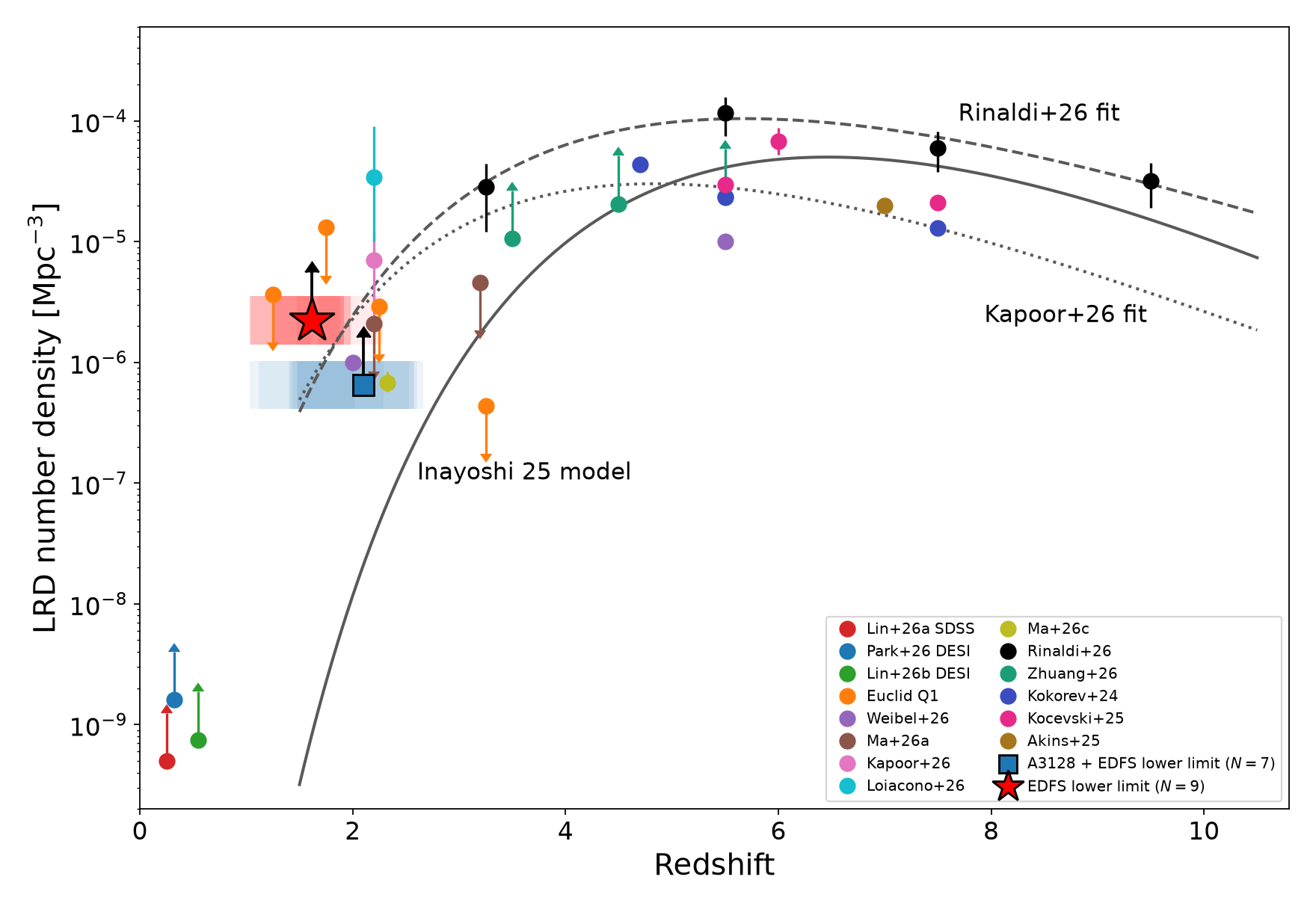}
    \caption{Number density of LRDs as a function of redshift. The blue square 
    and red star embedded in bars of varying greyscales show our lower limits at 
    $z\approx 2.2$ and $z\approx 1.6$, respectively, where the size of the bar
    indicates the redshift range over which the upper limit is applicable. The
    circles show the results from the literature at $z\lesssim1$ \citep[][]{Lin2026a,Lin2026b,Park2026}, at $z\sim1$--4 \citep[][]{Euclid2025,Ma2026a,Ma2026b,Weibel2026,Kapoor2026,Loiacono2026}, and at higher redshifts ($z\gtrsim4$) \citep[][]{Kokorev2024,Kocevski2025,Akins2025,Zhuang2026,Rinaldi2026}. 
    The upward and downward arrows indicate lower and upper limits, respectively. 
    The solid, dashed, and dotted curves show the model of 
    \citet[][]{Inayoshi2025} and the analytic fits of \citet[][]{Rinaldi2026} and 
    \citet[][]{Kapoor2026}, respectively.
    }
    \label{fig:lrd_nd}
\end{figure*}

   The most notable point of Figure~\ref{fig:lrd_nd} is that our lower limits
are inconsistent with the model of \citet[][]{Inayoshi2025}, where LRDs are
hypothesized as the first occurrence of AGN activities in newly formed seed 
black holes. On the other hand, the $z\approx 2.2$ lower limit is broadly 
consistent with the existing measurements (including upper limits) at similar 
redshifts \citep[][]{Euclid2025, Ma2026a, Weibel2026, Kapoor2026, Loiacono2026} 
and the analytic fits to the measurements over a wide redshift range
\citep[][]{Kapoor2026, Rinaldi2026}. However, the lower limit at 
$z\approx 1.6$ exceeds the two analytic fits. Considering that our final sample
is still made of LRD candidates lacking line width measurements, we can only
conclude that our current results are not in obvious conflict with the picture 
that LRDs become less abundant towards low redshifts.

   Meanwhile, we emphasize that our lower limits are obtained on the candidate
sample confined to $m_{158}<24$~mag, which corresponds to rest-frame $i$-band 
absolute magnitude of $M_i\lesssim -20.3$~mag at $z\approx 1.6$ and $B$-band 
absolute 
magnitude of $M_B\lesssim -21.0$~mag at $z\approx 2.2$. 
The majority of the existing JWST LRD samples at higher redshifts include many 
objects that are
much less luminous. Furthermore, many of the existing samples do not impose a
stringent criterion of compactness in morphology, and no photometric
sample can impose the line width requirement. Therefore, it is not 
straightforward to constraint the amplitude of the LRD number density decline at 
this stage.

\subsection{Limitations and Future Prospect}
\label{sec:limitation}

   The most severe limitation of this early Roman assessment is that the objects 
in our final sample are still candidates because we cannot yet measure the widths 
of Balmer lines. It is not impossible that some of these candidates are not LRDs 
after all if the line width requirement is imposed.
The prism spectroscopy cannot be used for this purpose due to 
its low resolution. The grism spectroscopy is only available for A3128; however,
the selection in this field is at $z\approx 2.2$ so that H$\alpha$ is beyond the 
grism spectral range (limited to $z<1.94$), and H$\beta$, while in range, is too 
weak in the current data for the width measurement. 

   Another important limitation is that the current spectroscopy is too shallow. 
Only $7$--8\% of our objects (even after limited to $m_{158}<24$~mag) 
can be identified of their redshifts, which makes our spectroscopic sample
highly incomplete.

   Two important lessons can also be learned from this pilot study. First, both
F062 and F087 are needed for Roman to address the LRD number density problem at
$z\lesssim 2$. Second, photometric selection relies only on the V-shaped SED
can be severely contaminated because strong emission lines can boost the
red band flux to create a V-shaped SED not pertaining to the continuum: 56\% of the objects in our spectroscopic sample no longer satisfy the V-shape criteria after the emission lines subtraction and were therefore rejected.
This effect is difficult to take into account without spectroscopy because the 
selection window is so wide that it would be hard to predict which bands could 
be boosted by emission lines.

   Even with caveats, our study using only the commissioning data still
demonstrates that Roman will be able to play a critical role in measuring the 
evolution of LRDs down to $z\approx 1$. To make a self-contained study by 
Roman alone, all what we will need is a large area with deep multi-band imaging 
including its two bluest bands and deep grism spectroscopy.

\section{Summary}
\label{sec:summary}

    In this work, we present a first assessment of the number density of LRDs at 
$z\approx 2.2$ and 1.6 using the Roman WFI imaging and grism/prism spectroscopy
commissioning data in the A3128 and EDFS fields. Within a total area of 
1.2~deg$^2$, more than 18,000 LRD candidates could be ``blindly'' selected based
on a V-shaped SED (in two sets of selection bands, or the ``z1p4'' and ``z2'' 
selections) and compactness in morphology as indicated by $r_{50}$. In order to
obtain reliable results from these shallow data, we limit to a bright magnitude
of $m_{158}<24$~mag where the compactness can be verified by visual inspection.
We further limit to only the objects (1) whose redshifts can be securely 
determined from the grsim/prism spectroscopy and (2) whose V-shaped SEDs are 
maintained after the subtraction of the emission line contributions from the 
broad-band flux. Our final sample consists of 16 objects at $z=1.416$--2.537, 
with a gap of $\Delta z \approx 0.25$ among them because the two sets of 
selection bands favor two different (albeit overlapping) redshift ranges. 

    As these commissioning data do not allow an assessment of the widths of 
their permitted lines, our 16 objects remain as LRD candidates in this stage. 
Assuming that they indeed are LRDs, we derive the lower limits of LRD number 
densities at $z\approx 2.2$ and 1.6, which are $6.5\times10^{-7}$~Mpc$^{-3}$ and 
$2.2\times10^{-6}$~Mpc$^{-3}$, respectively. These are lower limits because
our sample is confined to only a small subset (7--8\%) of the viable candidates 
at $m_{158}<24$~mag. Nonetheless, these lower limits are not in obvious conflict
with the suggested picture that LRDs decline in number density from
$z\approx 4$--8 to lower redshifts.

    The nature of LRDs is currently under hot debate, and the evolution of LRDs
carries rich information that is critical to the understanding of their 
underlying physics. If LRDs are indeed much less abundant at $z\lesssim 2$ than
at $z\approx 4$--8, we will need a wide field (at $\sim$deg$^2$ scale) that has
deep imaging and spectroscopic data of sufficient spatial and spectral 
resolutions to address this question. Our pilot study presented here demonstrates
that Roman will be the ideal facility for this purpose. 

\begin{acknowledgments}

We gratefully acknowledges funding from NASA Grant \#80NSSC24M0021, ``Project Infrastructure for the Roman Galaxy Redshift Survey". 
H.Y. acknowledge the support from the NSF grant AST-2307447, the NASA 
grant 80NSSC23K0491 and the University of Missouri Research Council grant 
URC-23-029. This work is based on observations made with the NASA Nancy Grace Roman Space Telescope 
during its commissioning phase, 
and obtained from the Mikulski Archive for Space Telescopes (MAST) at the Space Telescope Science Institute (STScI). 
The Roman mission is managed by NASA Goddard Space Flight Center, 
with science operations at STScI and science support at the Roman Science Support Center at Caltech/IPAC. 
All the Roman WFI data used in this paper can be found in MAST: \dataset[doi:10.17909/e6a8-s992]{https://doi.org/10.17909/e6a8-s992}.

\end{acknowledgments}

\appendix
\counterwithin{figure}{section}
\counterwithin{table}{section}

\section{Sources with Spectroscopic Redshifts}
\label{app:zspec}

   Table~\ref{tab:zspec} lists all the 36 sources discussed in 
Section~\ref{sec:spec}, which have redshifts determined using the Roman WFI
commissioning data: 31 in EDFS based on the prism spectroscopy,  and five in A3128 based on the grism spectroscopy. 

\begin{table}
\centering
\caption{Sources of V-shaped SEDs with spectroscopic redshifts}
\label{tab:zspec}
\begin{tabular}{lccc@{\hspace{2.5em}}lccc}
\hline\hline
ID & R.A. & Decl. & $z$ & ID & R.A. & Decl. & $z$ \\
   & (deg) & (deg) &    &    & (deg) & (deg) &     \\
\hline
\multicolumn{8}{c}{{\bf A3128}} \\
\hline
A3128\_197364$^{\triangle}$ & 52.861016 & $-52.616196$ & 2.537 & A3128\_397997$^{\triangle}$ & 52.824138 & $-52.261268$ & 2.255 \\
A3128\_175700 & 52.629780 & $-52.657127$ & 2.436 & A3128\_232526 & 52.445984 & $-52.542613$ & 2.249 \\
A3128\_041071$^{\triangle}$ & 52.783560 & $-52.946397$ & 2.307 &  &  &  &  \\
\hline
\multicolumn{8}{c}{{\bf EDFS}} \\
\hline
EDFS\_633244 & 58.996181 & $-49.188763$ & 2.500 & EDFS\_681172$^{\triangle}$ & 58.615289 & $-49.140648$ & 1.685 \\
EDFS\_672438 & 58.807879 & $-49.148849$ & 2.466 & EDFS\_385334$^{\triangle}$ & 58.253043 & $-49.404125$ & 1.671 \\
EDFS\_206028 & 58.384182 & $-49.549940$ & 2.318 & EDFS\_573116 & 58.188481 & $-49.247045$ & 1.660 \\
EDFS\_443375$^{\triangle}$ & 58.346471 & $-49.358366$ & 2.194 & EDFS\_316404 & 58.271812 & $-49.460510$ & 1.656 \\
EDFS\_555283 & 58.994430 & $-49.265845$ & 2.148 & EDFS\_572160$^{\triangle}$ & 59.357289 & $-49.249497$ & 1.642 \\
EDFS\_592106$^{\triangle}$ & 58.766927 & $-49.230811$ & 2.030 & EDFS\_421267 & 59.364373 & $-49.376042$ & 1.642 \\
EDFS\_498754$^{\triangle}$ & 58.869056 & $-49.315403$ & 1.983 & EDFS\_325877 & 59.073385 & $-49.453956$ & 1.638 \\
EDFS\_512712$^{\triangle}$ & 58.174667 & $-49.300971$ & 1.981 & EDFS\_238480$^{\triangle}$ & 58.708646 & $-49.525213$ & 1.627 \\
EDFS\_501951 & 58.830198 & $-49.311746$ & 1.977 & EDFS\_215079 & 58.307798 & $-49.542362$ & 1.599 \\
EDFS\_815539 & 59.013333 & $-48.979292$ & 1.889 & EDFS\_185576 & 59.009692 & $-49.569876$ & 1.595 \\
EDFS\_736257 & 59.183532 & $-49.084321$ & 1.887 & EDFS\_161269 & 59.228162 & $-49.591554$ & 1.589 \\
EDFS\_246753 & 59.195613 & $-49.516867$ & 1.873 & EDFS\_285456$^{\triangle}$ & 59.133775 & $-49.487115$ & 1.575 \\
EDFS\_315717 & 58.148744 & $-49.459746$ & 1.835 & EDFS\_835117 & 59.189303 & $-48.938998$ & 1.552 \\
EDFS\_737916$^{\triangle}$ & 58.642467 & $-49.083025$ & 1.723 & EDFS\_473761$^{\triangle}$ & 59.053690 & $-49.334702$ & 1.538 \\
EDFS\_512630 & 59.026067 & $-49.302536$ & 1.715 & EDFS\_022458$^{\triangle}$ & 58.627409 & $-49.778610$ & 1.416 \\
EDFS\_650490$^{\triangle}$ & 58.127057 & $-49.168876$ & 1.687 &  &  &  &  \\
\hline
\end{tabular}
\raggedright
\tablecomments{The EDFS redshifts are from the WFI prism spectra while those in
Abell~=3128 from the WFI grism. The sources marked with ${\triangle}$ are the LRD 
candidates in our final sample (see Section~\ref{sec:final_sample} and 
Table~\ref{tab:lines}).
}
\end{table}

\bibliography{sample631}{}
\bibliographystyle{aasjournal}

\end{document}